\documentclass[twocolumn]{aastex631}
\usepackage{amsmath}
\graphicspath{{Figures/}}
\shorttitle{Dormant BHs and merging BHs have similar masses}
\shortauthors{Shariat}
\begin{document}
\title{Dormant black holes and merging black holes have similar mass distributions}
\author[0000-0002-4424-1840]{Cheyanne Shariat}
\affiliation{Department of Astronomy, California Institute of Technology, Pasadena, CA 91125, USA}

\begin{abstract}
We compare the mass distribution of 22 dormant black hole (BH) candidates in Gaia DR4 with that of merging BH primaries detected through gravitational waves (GWs) by LIGO, Virgo, and KAGRA (GWTC-5.0). We find that BHs in detached au-scale binaries with solar-type companions and BHs in merging GW binaries have remarkably similar mass distributions. Both show a dominant peak near 8--$10\,M_\odot$, a dearth of BHs between 15 and $30\,M_\odot$, and a smaller concentration near $35\,M_\odot$. The mass distribution of the Gaia BHs shows a robust peak at $8.0^{+0.9}_{-0.9}\,M_\odot$ (90\% credible interval), $1.9^{+1.0}_{-1.0}\,M_\odot$ below the GW merger peak at $9.9\,M_\odot$. This offset may arise because the GW distribution considers only the more massive BH in each merger. Indeed, the Gaia BH masses are consistent with random draws from the GW mass distribution when both components of merging binaries are included ($p=0.57$). The two Gaia candidates above $30\,M_\odot$ lie near the second concentration in the GW merger distribution and orbit two of the most metal-poor stars in the sample. The Gaia sample is too small to firmly establish a second peak, but these systems may hint at an association between high BH masses and low metallicity. 
Injection-recovery tests show that Gaia is nearly uniformly sensitive to BHs between 5 and $40\,M_\odot$ in binaries like those detected, so the main features highlighted here are robust to selection.
The broad similarity of the mass distributions in BH-harboring binaries with very different evolutionary histories suggests that the BH mass distribution is largely set at formation by the core structure of massive stars before collapse.
\end{abstract}

\section{Introduction}
Gravitational-wave observations of merging black holes (BHs) have transformed our understanding of binary evolution and compact object formation \citep{Abbott2016}. The LIGO, Virgo, and KAGRA collaboration \citep{LIGOScientificCollaboration2015,Acernese2015,Akutsu2021} has now securely identified hundreds of merging binary BHs \citep{Abbott2023,Abac2026,LIGOScientificCollaboration2026b}. The mass distribution of the more massive BH in each merger ($m_1$) shows several notable features: it peaks near $10\,M_\odot$, falls by more than an order of magnitude by $15$--$20\,M_\odot$, shows a second feature near $35\,M_\odot$, and extends to higher masses \citep{Tiwari2021,Edelman2023,Callister2024,Abbott2023,Abac2026,LIGOScientificCollaboration2026b}.

The feature near $35\,M_\odot$ has been attributed to pulsational pair-instability supernovae, which remove mass from massive helium cores and produce a pile-up of BHs below the pair-instability mass gap \citep{Belczynski2016b,Talbot2018,Farmer2019}. However, the feature lies $\approx10\,M_\odot$ below the predicted lower edge of the mass gap \citep{Farmer2019,Hendriks2023}, and physically motivated pair-instability models struggle to reproduce it \citep{Golomb2024}. Dynamical assembly in star clusters may also contribute to the population of merging BHs at higher masses \citep{Antonini2025}.

The peak near $10\,M_\odot$ could arise during BH formation or through subsequent binary evolution. Massive stars that burn carbon and neon radiatively develop compact cores that are difficult to explode, producing BHs of similar mass from a range of progenitor masses \citep{Sukhbold2016,Patton2020,Schneider2021,Schneider2023}. Low-mass failed supernovae could also explain the sharp decline in the merger rate between 10 and $15\,M_\odot$ \citep{Legred2026}. Alternatively, the conditions for stable mass transfer can preferentially select binaries that merge with primary masses near $9\,M_\odot$ \citep{VanSon2022}. If the peak is set during BH formation, irrespective of the specific binary evolution processes, then it should also emerge in binaries with very different evolutionary histories, including those that never merge.

Dynamical masses of BHs in low-mass X-ray binaries cluster near $8\,M_\odot$ \citep{Bailyn1998,Ozel2010,Farr2011,CorralSantana2016}. However, these binaries have undergone mass transfer and are selected through outbursts, and their mass measurements can carry systematic uncertainties, complicating comparisons with merging BHs \citep{Kreidberg2012,Fishbach2022}. 
Gaia provides a complementary sample of BHs in wide binaries with luminous stars, no ongoing mass transfer, and a more readily characterized selection function \citep{Breivik2017,Chawla2022,ElBadry2024,Lam2025}.
The first three dormant BHs discovered with Gaia span two distinct mass ranges. Gaia BH1 and BH2 have masses near $9\,M_\odot$ \citep{ElBadry2023,Chakrabarti2023,ElBadry2023b}, and Gaia BH3 has a mass of $33\,M_\odot$ \citep{GaiaCollaboration2024}. BH1 and BH2 lie near the $10\,M_\odot$ peak seen in GW mergers, and BH3 lies near the $35\,M_\odot$ feature \citep{Fishbach2026,Wu2026}. 
These similarities hinted at a common mass distribution but were based on only $3$ systems, limiting statistical conclusions. Even hierarchical modeling of BH1 and BH2 that accounts for Gaia selection requires informative priors to constrain their underlying mass distribution \citep{Yamaguchi2026}.

Gaia DR4 now provides 26 high-confidence dormant BH candidates \citep{GaiaCollaboration2016,GaiaCollaboration2026}, allowing us to characterize the mass distribution of the detected population. In this Letter, we compare the Gaia BH mass distribution with that of merging BH primaries in GWTC-5.0. 
Section~\ref{sec:samples} describes the samples, Section~\ref{sec:fits} the fits, Section~\ref{sec:results} the results, Section~\ref{sec:selection} the selection effects, and Section~\ref{sec:origin} the implications for BH formation.

\begin{figure*}
\centering
\includegraphics[width=0.99\textwidth]{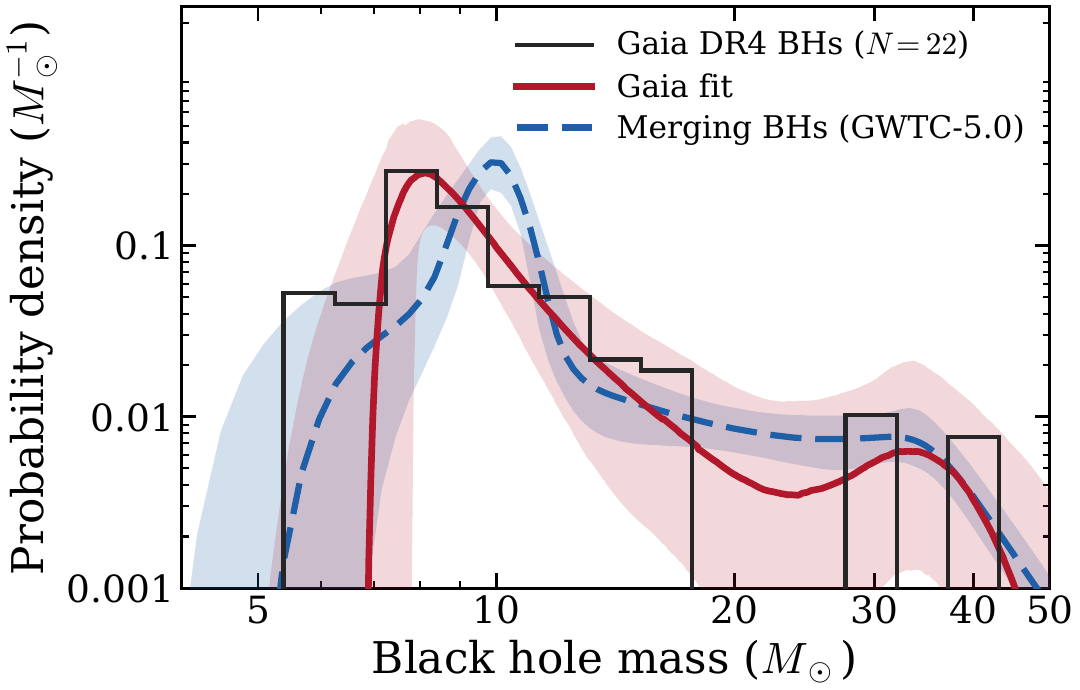}
\caption{Mass distributions of Gaia BH candidates and merging BH primaries. The black histogram shows the measured masses of the 22 Gaia DR4 candidates, normalized by the total number of candidates and the bin width. The red curve shows our fit to the Gaia detections, and the dashed blue curve shows the selection-corrected GWTC-5.0 primary-mass distribution at $z=0.2$. Each posterior draw is normalized to unit area between 5 and $100\,M_\odot$. Curves and shaded regions show the posterior medians and central 90\% credible intervals. \textbf{The two mass distributions are remarkably similar, with a dominant peak near 8--$10\,M_\odot$, a dearth of BHs at intermediate masses, and a smaller feature near $35\,M_\odot$.}}
\label{fig:mass}
\end{figure*}

\section{Samples}\label{sec:samples}
\subsection{Gaia BHs}
We use the 26 systems classified as solid dormant BH candidates by the Gaia collaboration \citep{GaiaCollaboration2026}, adopting one mass per system from their Table~1. Where available, the masses incorporate follow-up spectroscopy and joint orbit fits used by the discovery team to refine the orbital solutions and rule out luminous companions \citep{GaiaCollaboration2026,Arenou2026,Damerdji2026}. We exclude two systems with hot subdwarf companions and one with a white dwarf companion, since the BHs may have accreted some of the envelopes lost by these stars. We also exclude the one candidate found only by the single-lined spectroscopic search, because its selection depends on orbital inclination and differs from that of the astrometric searches (see below). This leaves 22 systems in our main sample. We repeat our analysis with all 26 candidates and find little change in the inferred mass distribution, as all four excluded systems have BH masses near the low-mass peak.

The Gaia candidates were identified through three searches with different selection criteria \citep{GaiaCollaboration2026}:
\begin{enumerate}
    \item \textit{Astrometric orbits} (18 candidates). For a dark companion of mass $m$ orbiting a star of mass $M_\star$, the astrometric mass function is $f_a=m^3/(m+M_\star)^2$. The search required $f_a>2\,M_\odot$. Candidates with minimum companion masses less than or equal to twice the mass of the luminous star were classified as uncertain, since a stripped star orbiting a main-sequence companion could produce the observed signal.

    \item \textit{Combined astrometric and spectroscopic orbits} (four candidates). The same criteria apply, with the additional requirement of $f_a>3\,M_\odot$ for high-confidence candidates.

    \item \textit{Single-lined spectroscopic orbits} (one candidate). Spectroscopic orbits measure $f_a\sin^3 i$, where $i$ is the orbital inclination. The search required a minimum companion mass above $5\,M_\odot$, along with cuts on radial-velocity significance, number of visits, and apparent magnitude. These criteria also disfavor face-on binaries. We exclude this candidate from our main sample.
\end{enumerate}
For the hosts of the astrometric and combined candidates in our sample, the mass cuts exclude companions below 3.0--$4.7\,M_\odot$. We emphasize that while the Gaia BH census is incomplete, the selection cuts primarily affect BHs below $5\,M_\odot$. Our injection-recovery tests (Section~\ref{sec:selection}) further reveal little mass-dependent selection bias between 5 and $40\,M_\odot$ for binaries like those detected. We therefore expect the main features of the mass distribution over this range to be relatively robust, enabling a meaningful comparison with merging BHs.

\subsection{Merging BHs}
We compare the Gaia BHs with the population of merging binary BHs inferred from GWTC-5.0 \citep{LIGOScientificCollaboration2026b}. The LVK population analysis includes 259 binary BH candidates with false alarm rates below $1\,{\rm yr}^{-1}$ and both component masses above $3\,M_\odot$ at 99\% credibility. They use hierarchical Bayesian inference to account for individual mass uncertainties and the sensitivity of the GW detectors, which preferentially detect massive binaries \citep{Mandel2019,Thrane2019}. Their {\tt Default} BBH model describes the primary-mass distribution as a broken power law with two Gaussian components and a smooth low-mass turnover. The inferred distribution peaks near $10\,M_\odot$, with $72^{+7}_{-9}\%$ of mergers having primary masses between 8 and $15\,M_\odot$. The power-law slope steepens from $\alpha_1=1.5^{+1.0}_{-1.4}$ to $\alpha_2=5.4^{+1.4}_{-1.6}$ at $37.5^{+10.9}_{-7.8}\,M_\odot$, where $dN/dm_1\propto m_1^{-\alpha}$. These broad features are also recovered with their more flexible {\tt PixelPop} model \citep{Heinzel2025}.

We adopt all 8,200 posterior draws from the {\tt Default} BBH model \citep{LIGOScientificCollaboration2026b,LIGOScientificCollaboration2026}, evaluating the differential merger rate at $z=0.2$, where the rate is best constrained. We consider the primary mass $m_1$, defined as the larger source-frame mass in each merger. The LVK analysis does not account for the additional selection introduced by the component-mass cut, so the inferred distribution below $\approx8\,M_\odot$ should be interpreted with caution \citep{LIGOScientificCollaboration2026b}.

\section{Mass distributions}\label{sec:fits}

We model the mass distribution of the Gaia BH candidates following the LVK population analysis \citep{LIGOScientificCollaboration2026b}. Our fiducial model consists of a broken power law and two Gaussian components, with a smooth turnover at low masses. Given the small Gaia sample, we also consider two simpler models: a single power law with one Gaussian component and a tapered power law without any Gaussian components. These allow us to test whether the Gaia data require distinct peaks in the mass distribution. Appendix~\ref{app:fit} describes the models and their priors.

We denote the probability density per unit BH mass among the Gaia detections as $p_{\rm G}(m\mid\theta)$, where $\theta$ represents the population parameters. To account for uncertainties in the individual BH masses, we approximate the mass likelihood $L_i(m)$ of each candidate by a Gaussian on either side of its reported mass, with widths given by the lower and upper uncertainties, respectively. The likelihood of the population parameters is then
\begin{equation}
  {\cal L}(\theta) \propto \prod_{i=1}^{N}\int L_i(m)\,p_{\rm G}(m\mid\theta)\,dm.
\end{equation}
The reported mass uncertainties account for uncertainties in both the orbital parameters and the mass of the luminous star. Our approximation neglects the priors adopted when inferring the individual BH masses, since the full mass posteriors and their priors are unavailable.

Our fit describes the mass distribution of the detected Gaia candidates, whereas the GW distribution accounts for observational selection. We investigate in Section~\ref{sec:selection} how the probability that a BH binary enters the Gaia catalog and passes the selection cuts affects our inferred distribution. We find that our main results are largely insensitive to these selection effects.

For each Gaia and GW posterior draw, we normalize the density over $5$--$100\,M_\odot$ and define the low-mass peak as the maximum of the density between 5 and $20\,M_\odot$. We estimate differences between the distributions by pairing independent Gaia and GW posterior draws. Unless stated otherwise, we quote posterior medians and central 90\% credible intervals.

\section{Results}\label{sec:results}
Figure~\ref{fig:mass} compares the mass distributions of Gaia BH candidates and merging primaries. Both distributions have three similar features.

\textit{A concentration at low masses.} The majority of BHs in both populations have masses between 8 and $15\,M_\odot$: $59^{+22}_{-20}\%$ of the detected Gaia population and $71^{+7}_{-8}\%$ of merging primaries. Of the 22 Gaia candidates, 8 have reported masses below $8\,M_\odot$, 11 lie between 8 and $15\,M_\odot$, and 3 exceed $15\,M_\odot$.

\textit{A dearth at intermediate masses.} From the low-mass peak to $15\,M_\odot$, the probability density drops by a factor of 29 (6--195) for Gaia and 28 (16--46) for GW primaries. None of the $22$ Gaia candidates has a mass between 18 and $31\,M_\odot$. Given the small sample size, this gap is unsurprising: 38\% of mock samples of 22 BHs drawn from our fitted Gaia distribution contain no BHs between 20 and $30\,M_\odot$. Thus, the Gaia data reveal a {\it dearth} of BHs at intermediate masses but do not require a {\it gap} in the underlying mass distribution.

\textit{A tail at high masses.} Both distributions extend beyond $30\,M_\odot$. Two Gaia candidates have masses of $31.1$ and $37.4\,M_\odot$, near the second feature in the GWTC-5.0 primary-mass distribution at $\approx35\,M_\odot$ \citep{LIGOScientificCollaboration2026b}. Both orbit metal-poor stars, with metallicities of $[{\rm M/H}]=-1.9$ and $-1.3$ inferred from Gaia XP spectra \citep{GaiaCollaboration2026,Andrae2023}. Of the remaining 20 hosts, 19 have reported metallicities of $-0.4\le[{\rm M/H}]\le+0.3$. Metal-poor massive stars lose less mass through winds \citep{Vink2001,Vink2008} and can therefore form more massive BHs \citep{Mapelli2009,Belczynski2010,Fryer2012,Belczynski2016}, as proposed for Gaia BH3 \citep{GaiaCollaboration2024}.
While Gaia detects candidates at masses near the second GW feature, two systems are insufficient to establish a second peak. 

A potential difference between the two distributions is the location of the low-mass peak. The Gaia distribution peaks at $8.0\,M_\odot$ (7.1--8.9), compared to $9.9\,M_\odot$ (9.5--10.3) for merging BH primaries. The difference is $1.9^{+1.0}_{-1.0}\,M_\odot$, with the Gaia peak lying below the merger peak in 99.6\% of paired posterior draws ($2.6\sigma$). This modest offset may arise in part because we compare Gaia BHs with the {\it more massive BH} in each GW merger. Indeed, the median primary- and secondary-mass distributions inferred with the flexible {\tt PixelPop} model in GWTC-5.0 peak at $9.7\,M_\odot$ and $8.9\,M_\odot$, respectively \citep[Fig.~7]{LIGOScientificCollaboration2026b}. The Gaia peak is thus closer to that of merging BH secondaries, and the current data do not provide compelling evidence for different characteristic BH masses at formation.

To test this directly, we draw samples of 22 BHs between 5 and $100\,M_\odot$ from the intrinsic population for each posterior draw of the GWTC-5.0 {\tt Default} model, add Gaia-like fractional mass uncertainties, and compare them with the Gaia sample (Table~\ref{tab:draw23}; Appendix~\ref{app:draw23}). We include both BHs in each merger with equal weight, using the mass-ratio distribution of the {\tt Default} model. All statistics are consistent with the Gaia sample, and a Kolmogorov--Smirnov test gives a posterior predictive $p=0.57$. Samples of merging primaries alone contain too few BHs below $10\,M_\odot$ and too high a median mass ($p=0.04$). The two Gaia BHs above $30\,M_\odot$ are consistent with the 0--4 predicted by the GW samples. The absence of BHs between 20 and $30\,M_\odot$ occurs in 21\% of GW samples. The Gaia BHs are thus statistically consistent with the full population of merging BHs.

\begin{deluxetable}{lcc}
\tablecaption{Comparison of Gaia and merging BH masses\label{tab:draw23}}
\tablehead{
\colhead{Statistic} & \colhead{Gaia} & \colhead{GWTC-5.0 draws}
}
\startdata
$N(m>30\,M_\odot)$        & 2   & 0--4 \\
$N(m<10\,M_\odot)$        & 14  & 8--16 \\
$N(8\le m\le15\,M_\odot)$ & 11  & 8--16 \\
$N(20<m<30\,M_\odot)$     & 0   & 0--4 \\
Median ($M_\odot$)        & 9.0 & 8.6--11.1 \\
KS test                 & --- & $p=0.57$ \\
\enddata
\tablecomments{The GWTC-5.0 column gives central 90\% intervals for many samples of $N=22$ BHs drawn between 5 and $100\,M_\odot$ from the {\tt Default} model of \citet{LIGOScientificCollaboration2026b}, weighting both components of merging binaries equally and adding Gaia-like fractional mass uncertainties.}
\end{deluxetable}

The location of the primary Gaia BH peak is robust to our choice of sample and model. Including the three systems with WD or sdB companions, all of which have BH masses between 8 and $15\,M_\odot$, shifts the peak from 8.0 to $8.2\,M_\odot$. Including the spectroscopic candidate instead shifts it to $8.1\,M_\odot$. Fitting a power law with a single Gaussian component yields a peak at $8.0\,M_\odot$ (7.0--8.9), and removing any individual candidate from this fit yields a median peak mass between 7.9 and $8.2\,M_\odot$. Even a tapered power law without a Gaussian component peaks at $7.8\,M_\odot$ (6.9--8.7) and predicts the masses of held-out candidates about as well as the one-Gaussian model. Thus, the Gaia data robustly establish a characteristic BH mass near $8\,M_\odot$.

\section{Selection effects}\label{sec:selection}

Both Gaia and GW detectors preferentially detect more massive BHs. For GW detectors, this bias is accounted for in the GWTC-5.0 population analysis. For Gaia, more massive BHs produce larger astrometric orbits at fixed orbital period, distance, and luminous-star mass. However, for many long-period BH binaries, the astrometric orbit is sufficiently large that parallax precision, rather than the detectability of the orbit, limits the distance out to which Gaia can detect them \citep{GaiaCollaboration2026,ElBadry2024}. The extent to which Gaia favors more massive BHs therefore depends on the underlying distributions of orbital periods and stellar companion properties \citep{ElBadry2024,Nagarajan2025}.

We investigate the effects of Gaia selection on the inferred BH mass distribution in two ways.

\textit{1. Sensitivity to mass-dependent selection.} Studies of the Gaia astrometric selection function suggest that the detection probability depends only weakly on companion mass at fixed orbital period \citep{Lam2025,Fishbach2026}. We test this assumption by bracketing the mass dependence with simple parametric detection efficiencies. Early GW population analyses took a similar approach and approximated the detector sensitivity as a power law in primary mass, $VT\propto m_1^{2.2}$ \citep{Fishbach2017}. We assume a relative detection efficiency $\epsilon(m)\propto m^\beta$, divide each Gaia posterior draw by $\epsilon(m)$, and renormalize the resulting mass distribution. Varying $\beta$ between $-2$ and $+2$ has little effect on the location of the peak, which remains between 7.8 and $8.1\,M_\odot$. We also consider a detection efficiency proportional to the volume over which an astrometric orbit is detectable. At fixed orbital period and luminous-star mass, the maximum detection distance scales with the photocenter semimajor axis $a_0$, so that $\epsilon\propto a_0^3\propto m^3/(m+1\,M_\odot)^2$ for a solar-mass companion. Under this prescription, the distribution peaks at $7.9\,M_\odot$, and the fraction of BHs between 8 and $15\,M_\odot$ increases to 63\%. The relative abundance of high-mass BHs is considerably more sensitive to selection: the inferred fraction of BHs above $30\,M_\odot$ varies from 50\% for $\beta=-2$ to 0.6\% for $\beta=2$, compared to 9\% for merging BH primaries.

\textit{2. Injection-recovery tests.} We next forward-model Gaia observations of BH binaries using {\tt gaiamock} \citep{ElBadry2024}, which we have adapted to the DR4 processing \citep{Arenou2026}. For each binary, we compute the times and scan angles of the Gaia observations at its sky position from the DR4 scanning law, randomly removing 13\% of them to mimic missing transits. We then simulate the along-scan position of the photocenter in each CCD observation, assuming that the BH emits no light, and add noise appropriate for the source magnitude. We fit the mock data following the DR4 non-single-star pipeline: a single-star solution with outlier rejection \citep{Hernandez2026}, followed by acceleration and orbital models, with the preferred model selected by the Bayesian information criterion and subject to the DR4 acceptance and publication criteria \citep{Arenou2026}. We adopt the observed luminous-star masses, orbital periods, eccentricities, parallaxes, and magnitudes of the 18 astrometrically discovered BH binaries in our sample. For each binary, we inject BHs with masses of 5, 6, 8, 10, 15, 30, and $40\,M_\odot$, with three realizations of orbital orientation, phase, and noise at each mass (54 trials per mass). We count a trial as recovered if Gaia would publish an orbital solution whose period and photocenter semimajor axis lie within 20\% and 30\% of their input values, and whose astrometric mass function passes the BH selection cuts of Section~\ref{sec:samples}. The recovery efficiency increases from 78\% at $5\,M_\odot$ to 85\% at $10\,M_\odot$ and remains between 83\% and 85\% up to $40\,M_\odot$. Thus, for binaries like those detected by Gaia, the recovery efficiency depends only weakly on BH mass.

Taken together, these tests suggest that the similarities between the Gaia and GW mass distributions are not an artifact of Gaia selection. For binaries like those in our sample, Gaia is nearly equally sensitive to BHs near the low-mass peak and those at intermediate and high masses. Moreover, even strong mass-dependent selection has little effect on the location of the Gaia peak. While the relative abundance of high-mass BHs remains uncertain, the concentration of BHs near 8--$10\,M_\odot$ and the steep decline toward higher masses appear to be features common to both populations.

\section{Implications for BH formation}\label{sec:origin}

The similar mass distributions of dormant and merging BHs suggest that their characteristic mass scale is set during BH formation. However, the observed mass distributions also depend on how BH binaries form and which systems survive their subsequent evolution. We discuss these processes and their implications for the Gaia BH population below.

\subsection{Core-collapse physics} 
The similar mass distributions of dormant and merging BHs suggest that their characteristic mass scale is set during BH formation. The outcome of core collapse depends sensitively on the structure of the stellar core, which varies non-monotonically with progenitor mass \citep{OConnor2011,Ugliano2012,Sukhbold2014,Ertl2016,Muller2016,Sukhbold2016,Sukhbold2018,Patton2020}. Stars that fail to explode form BHs with masses comparable to those of their helium or carbon-oxygen cores \citep{Kochanek2014,Kochanek2015,Raithel2018,Ertl2020,Burrows2025}. Preferential BH formation over a narrow range of core masses can thus produce a peak in the BH mass distribution followed by a dearth at higher masses \citep{Schneider2021,Schneider2023,Disberg2023,Willcox2025,Willcox2026}. Indeed, the inferred GW merger rate peaks near $10\,M_\odot$ and is consistent with zero between 12 and $16\,M_\odot$ \citep{Legred2026}.

In the models of \citet{Schneider2023}, stars stripped through binary mass transfer develop compact cores that are difficult to explode when neutrino losses dominate during carbon or neon burning \citep[see also][]{Laplace2021,Schneider2021}. This gives rise to two concentrations of BHs near 9 and $16\,M_\odot$. In their early Case B models, the low-mass peak occurs at 9.0 and $9.3\,M_\odot$ at solar and one-tenth solar metallicity, respectively. Similar core masses favor BH formation in stars that have accreted mass or undergone stellar mergers \citep{Schneider2024}. A characteristic BH mass near $9\,M_\odot$ thus emerges from stars with different evolutionary histories. At higher masses, stellar winds limit the masses of BHs that can form at solar metallicity \citep{Belczynski2010,Kruckow2024}. This may explain why both Gaia BHs above $30\,M_\odot$, including Gaia BH3, orbit metal-poor stars \citep{GaiaCollaboration2024,ElBadry2024b,GaiaCollaboration2026}.

\subsection{Binary formation channels}
Binary evolution can also introduce features in the BH mass distribution. For example, stable mass transfer preferentially produces merging BH primaries near $9\,M_\odot$ \citep{VanSon2022}. The evolutionary histories of the Gaia BHs, however, are likely quite different from those of merging BHs. Common-envelope evolution generally produces orbits much tighter than those of Gaia BH1 and BH2 \citep{ElBadry2023b,Shikauchi2023}, with BH1 requiring a common-envelope efficiency of $\alpha_{\rm CE}>5$ \citep{ElBadry2023}. Other isolated-binary formation scenarios invoke highly non-conservative stable mass transfer \citep{Mapelli2026,Olejak2026}, eruptive mass loss at periastron \citep{Xu2026}, suppressed supergiant expansion \citep{Gilkis2024}, winds strong enough to prevent interaction \citep{Kruckow2024}, or weak, finely oriented natal kicks \citep{Kotko2024}. Thus far, some of these standard isolated-binary models predict too few Gaia BHs \citep{Nagarajan2025,Chawla2026}. Simulations of dynamically formed Gaia BHs in star clusters, on the other hand, overproduce Gaia BHs by over an order of magnitude \citep{Rastello2023,DiCarlo2024,Tanikawa2024}. 
Hierarchical triples provide another possible formation channel \citep{Generozov2024,Naoz2025,Li2026}, although the number of Gaia BHs expected from this channel has not been tested yet. The wider and more metal-poor system Gaia BH3 may have formed through isolated evolution without mass transfer \citep{ElBadry2024b,Iorio2024} or through dynamical assembly \citep{MarinPina2024,MarinPina2026}.

The relative abundance of BHs at different masses may help distinguish between these formation channels. Dynamical assembly preferentially pairs stars with more massive BHs \citep{DiCarlo2024,Fantoccoli2025,MarinPina2026b}. In the models of \citet{DiCarlo2024}, all Gaia-detectable binaries with BH masses above $\approx10\,M_\odot$ form dynamically, while \citet{MarinPina2026b} predict that $\approx20\%$ of dormant BHs detected in DR4 have masses above $30\,M_\odot$. Formation through inner binary mergers in hierarchical triples also produces relatively top-heavy BH mass distributions \citep{Generozov2024,Li2026}. In contrast, isolated-binary models adopting the rapid remnant mass prescription of \citet{Fryer2012} produce a peak near 8--$10\,M_\odot$ \citep{Mapelli2026}. The observed Gaia distribution peaks at $8.0\,M_\odot$, with only 2/22 candidates having masses above $30\,M_\odot$. While the location of the peak is robust to Gaia selection, the relative abundance of high-mass BHs remains uncertain (Section~\ref{sec:selection}). The observed dearth of BHs between 15 and $30\,M_\odot$ also appears broader than the gaps predicted by the formation models discussed above.
With 22 systems, the current sample cannot yet distinguish these channels. 

\subsection{Natal kicks and binary survival}
The mass distribution of Gaia BHs may be intrinsically biased toward BHs that receive relatively small natal kicks. Wide binaries with low-mass stellar companions are more easily disrupted at core collapse than the tighter, more massive binaries that are progenitors of merging BHs \citep{Fishbach2026}. Inferred BH natal kicks range from nearly zero \citep[e.g.,][]{VignaGomez2024,Burdge2024,Shariat2025} to $\gtrsim100\,{\rm km\,s^{-1}}$ \citep[e.g.,][]{Repetto2012,Repetto2017,Atri2019,Kimball2023,Nagarajan2025b}. If natal kicks decrease with increasing fallback \citep[e.g.,][]{Fryer2012,Mandel2020,Burrows2024}, binary survival may favor more massive BHs \citep{Mapelli2026,Wagg2026}. The importance of binary survival and orbital evolution is illustrated by the Galactic population models of \citet{Wagg2026}. Adopting the remnant mass prescription of \citet{Maltsev2025} and \citet{Willcox2025} increases the relative abundance of BHs near the low-mass peak compared to their fiducial model. However, restricting the two populations to binaries with semimajor axes between 0.3 and 10 au reverses this trend. Binary evolution can thus substantially alter the BH mass distribution even before observational selection comes into play.

Despite the many ways in which binary evolution can modify the BH mass distribution, the distributions of dormant and merging BHs in Figure~\ref{fig:mass} are remarkably similar. This suggests that both the concentration of BHs near 8--$10\,M_\odot$ and the dearth at intermediate masses are largely imprinted at BH formation by the core structure of massive stars. The Gaia BH population thus provides an independent test of remnant mass prescriptions developed to explain the GW mass distribution. Quantitatively distinguishing between formation channels will require forward-modeling their predicted populations through the Gaia selection function \citep{ElBadry2024,Nagarajan2025}. The mass distributions of dormant and merging BHs, when modeled together, offer a means of disentangling the physics of BH formation from the subsequent evolution of BH binaries.

\section*{acknowledgments}
We thank Kareem El-Badry for useful discussions. 
This work benefited from the Pasadena Gaia DR4 Hackathon, hosted by the Carnegie Observatories.
C.S. acknowledges support from the Department of Energy Computational Science Graduate Fellowship. This material is based upon work supported by the U.S. Department of Energy, Office of Science, Office of Advanced Scientific Computing Research, under Award Number DE-SC0026073.

\facilities{Gaia, LIGO}

\software{numpy \citep{Harris2020}, scipy \citep{Virtanen2020}, matplotlib \citep{Hunter2007}, healpy \citep{Zonca2019,Gorski2005}, gaiamock \citep{ElBadry2024}}
OpenAI Codex was used to assist code development and figure preparation. The authors verified all results and accept responsibility for the intellectual integrity of the presented work.

\appendix
\twocolumngrid
\section{Gaia mass models}\label{app:fit}

We describe the priors and numerical methods used to fit the Gaia BH mass distribution and test the sensitivity of our results to these choices. We fit the mass distribution of the detected BHs without correcting for selection, using the likelihood described in Section~\ref{sec:fits}.

\begin{figure}
\centering
\includegraphics[width=0.9\columnwidth]{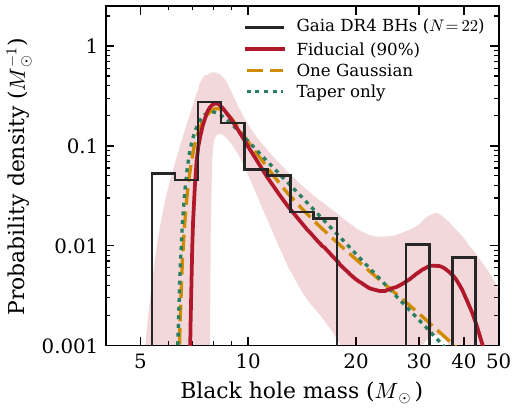}
\caption{Sensitivity of the inferred Gaia BH mass distribution to the adopted parameterization. The histogram and normalization are the same as in Figure~\ref{fig:mass}. The red curve and shaded region show the pointwise median and central 90\% credible interval of the fiducial model. The dashed and dotted curves show the medians of the one-Gaussian and taper-only models, respectively. \textbf{All three models peak between 7.8 and $8.1\,M_\odot$ and differ primarily above $20\,M_\odot$, where the data are sparse.}}
\label{fig:models}
\end{figure}

\textit{Fiducial model.} We adopt the GWTC-5.0 primary-mass parameterization of \citet{LIGOScientificCollaboration2026b}, which consists of a broken power law and two Gaussian components with a smooth turnover at low masses. The broken power law is continuous at the break and proportional to $m^{-\alpha}$ on either side. We adopt independent uniform priors between $-4$ and 12 on the two slopes and between 20 and $50\,M_\odot$ on the break mass. The Gaussian centers have uniform priors on $5$--$20$ and $25$--$60\,M_\odot$, and their standard deviations have uniform priors between 0 and $10\,M_\odot$. The mixture weights are uniform on the simplex.

We truncate all three components below a common minimum mass, drawn uniformly between 3 and $10\,M_\odot$, and normalize each component separately before mixing. We multiply the mixture by the smooth low-mass taper of \citet{LIGOScientificCollaboration2026b}, with a taper width drawn uniformly between 0 and $10\,M_\odot$. The mixture weights thus specify the relative contributions of the components before tapering. We normalize the resulting density between the minimum mass and $300\,M_\odot$.

\textit{Numerical implementation.} We evaluate the density on a mass grid, integrating the power-law and Gaussian components exactly within each cell and evaluating the taper and mass likelihoods at the cell center. We sample the posterior with four independent sequential Monte Carlo runs of 4,096 particles each, which yield median peak masses between 7.93 and $8.02\,M_\odot$. After fitting, we renormalize each posterior draw over $5$--$100\,M_\odot$ for comparison with the GW mass distribution.

\textit{Alternative models and priors.} We also fit a single power law with one Gaussian component, adopting uniform priors on the power-law slope ($0.25$--$8$), Gaussian weight before tapering ($0$--$1$), Gaussian center ($5$--$20\,M_\odot$), Gaussian width ($0.25$--$8\,M_\odot$), minimum mass ($2$--$8\,M_\odot$), and taper width ($0.15$--$6\,M_\odot$). We normalize the density up to $150\,M_\odot$. The taper-only model omits the Gaussian component and adopts the same priors on the remaining parameters.

Figure~\ref{fig:models} compares the three models, all of which peak near $8\,M_\odot$. We further test the sensitivity of the peak to our priors by changing the upper limit of the minimum-mass prior to 5 or $10\,M_\odot$, broadening the priors on the slope and taper width, and adopting a log-uniform prior on the Gaussian width. The median peak mass remains between 8.17 and $8.24\,M_\odot$ across these tests. The location of the peak is thus robust to both the adopted parameterization and the choice of priors.

\section{Samples drawn from the GWTC-5.0 population}\label{app:draw23}

We test whether the Gaia masses are consistent with a random sample of merging BHs (Table~\ref{tab:draw23}). We use 2,000 randomly chosen posterior draws of the GWTC-5.0 {\tt Default} model \citep{LIGOScientificCollaboration2026b}. For each draw, we sample primary masses from the released intrinsic primary-mass distribution at $z=0.2$, which includes no GW detection weighting. We draw the mass ratio $q$ of each binary from the pairing function of the same model, $p(q\,|\,m_1)\propto q^{\beta}\,S(qm_1)$, where $S$ is the smooth low-mass taper applied to the secondary mass. We use the values of $\beta$, the secondary minimum mass, and the taper width from the same posterior draw. The resulting mass-ratio distributions match the released ones to within 0.01 in cumulative probability. We then keep one randomly chosen BH from each binary, so that primaries and secondaries carry equal weight, and retain BHs between 5 and $100\,M_\odot$.

For each posterior draw, we generate 10 samples of 22 BHs. We scatter each mass by a split-normal error whose fractional lower and upper widths are those of a randomly chosen Gaia candidate. Table~\ref{tab:draw23} lists the central 90\% range of each statistic across all 20,000 samples. For the Kolmogorov--Smirnov test, we compute the distance between each sample and the GW mass distribution of the same posterior draw, estimated from 3,000 additional BHs. We compute the same distance for the Gaia sample. The posterior predictive $p$-value is the fraction of samples with a larger distance than the Gaia sample. We repeat the procedure using primaries alone. None of these comparisons includes Gaia selection.

\bibliographystyle{aasjournal}

\bibliography{refs}
\end{document}